\documentclass[twocolumn]{aastex631}
\usepackage{subfigure}
\usepackage{graphicx}
\usepackage{enumitem}

\makeatletter
\AtBeginDocument{%
  \ifx\linenumbers\undefined\else
    \nolinenumbers
  \fi
  \let\if@lineno\iffalse
}
\makeatother

\shorttitle{Accretion Disk-Wind Driven Angular Momentum Loss in LMXBs}
\shortauthors{Fan et al.}

\begin{document}


\title{Shrink or Expand: Accretion Disk-Wind Driven Angular Momentum Loss Reshapes the Fate of Low-Mass X-ray Binaries}


\author[0009-0006-0116-5175]{Yun-Ning Fan}
\affil{School of Astronomy and Space Science, Nanjing University,Nanjing 210046, People’s Republic of China}
\affil{Key Laboratory of Modern Astronomy and Astrophysics (Nanjing University), Ministry of Education, Nanjing 210023, People’s Republic of China}
\affiliation{Yingtian Laboratory of Space Astronomy Science and Engineering, Nanjing 210033, P. R. China}

\author[0000-0002-0584-8145]{Xiang-Dong Li}
\affil{School of Astronomy and Space Science, Nanjing University,Nanjing 210046, People’s Republic of China}
\affil{Key Laboratory of Modern Astronomy and Astrophysics (Nanjing University), Ministry of Education, Nanjing 210023, People’s Republic of China}
\affil{Yingtian Laboratory of Space Astronomy Science and Engineering, Nanjing 210033, P. R. China}

\begin{abstract}
Angular momentum loss (AML) governs the orbital evolution and final evolutionary fate of low-mass X-ray binaries (LMXBs). Accretion disk winds, ubiquitously observed in accreting X-ray binary systems, are theoretically expected to remove angular momentum far more efficiently than conventional isotropic re-emission. Nevertheless, their long-term evolutionary effects on LMXB populations remain poorly quantified. Here, we implement a physically motivated disk-wind AML prescription within the MESA stellar evolution code and perform systematic simulations of neutron star LMXB evolution. Our model grid covers initial donor masses of $1.0$–$3.0\,M_\odot$ and orbital periods spanning the bifurcation boundary. We compare disk-wind-driven evolutionary outcomes with those predicted by standard isotropic re-emission models. Our results show that disk-wind-enhanced AML systematically extends the bifurcation period and broadens the parameter space for ultra-compact X-ray binary (UCXB) formation. For binaries with initial orbital periods above the canonical bifurcation threshold, disk-wind AML can drive prominent orbital contraction and intensified mass transfer, in contrast to the orbital expansion predicted by standard models under identical initial conditions. This evolutionary discrepancy naturally reproduces a population of binary pulsars hosting low-mass carbon-oxygen white dwarf companions and generates a unique non-monotonic turnover in the orbital period–helium white dwarf mass relation, a feature absent in standard evolutionary frameworks. For systems with initial periods below the bifurcation boundary, accelerated orbital decay enhances UCXB formation efficiency by severalfold. Our simulations highlight that disk-wind-driven AML may constitute a critical, previously underappreciated physical mechanism that reshapes LMXB evolutionary pathways and the observed demographic properties of Galactic binary pulsars.
\end{abstract}


\section{Introduction}
X-ray binaries (XRBs) comprise a compact object and a stellar companion, with radiative luminosities typically ranging from \(10^{34}\) to \(10^{38}~\rm erg~s^{-1}\). Their high-energy emission originates from mass accretion from the donor star onto the compact object \citep{Zeld66,Shkl67}. Conventionally, XRBs are divided into two major subclasses based on the donor stellar mass. High-mass X-ray binaries (HMXBs) host donor stars with masses \(\ge 10\,M_\odot\) and primarily accrete mass via stellar wind capture. In contrast, low-mass X-ray binaries (LMXBs) harbor low-mass donors (\(\lesssim 1\,M_\odot\)) that transfer material through Roche-lobe overflow (RLOF), forming a persistent accretion disk around the compact object \citep{Lewi95,Taur99,Pods02}.

LMXBs are generally older binary systems with typical ages of \(5-13\) Gyr, yet their detailed formation pathways remain poorly constrained \citep{Li15}. Their long-term orbital and stellar evolution is predominantly regulated by angular momentum loss (AML) mechanisms. Established AML channels include gravitational wave radiation \citep[e.g.,][]{Weis16}, magnetic braking \citep[e.g.,][]{Rapp83,Just06,Van19}, and mass loss like isotropic winds from the accreting compact objects (called isotropic re-emission) or formation of a circumbinary disk  \citep[e.g.,][]{Chen06}. More recently, accretion disk winds have been proposed as a promising, additional AML channel operating in LMXB systems \citep{Gall24}.

As an extreme subset of LMXBs, ultra-compact X-ray binaries (UCXBs) are defined by extremely short orbital periods (\(P_{\rm orb} \lesssim 1\,\rm hr\)) \citep{Rapp82,Nels86,Nele10}. Roughly 50 UCXB candidates have been identified in the Milky Way, with only one extragalactic candidate confirmed in M31 \citep{Nele10,Arma23,Zhang24}. In the Galactic field, isolated binary evolution dominates UCXB formation. Based on the progenitor donor type, standard formation channels are categorized into three regimes: white dwarf (WD) donor, helium star donor, and evolved main-sequence (MS) donor channels \citep[see][for a recent review]{Wang26}.

The evolved MS donor channel produces UCXBs from progenitor systems with initial orbital periods shorter than the critical bifurcation period \(P_{\rm bif}\). Defined for zero-age main-sequence (ZAMS) donors, \(P_{\rm bif}\) separates convergent evolutionary tracks that lead to UCXB formation from divergent tracks that avoid ultra-compact configurations \citep{Pylyser1988,Pylyser1989}. Critically, the value of \(P_{\rm bif}\) is highly sensitive to the efficiency of dominant AML processes \citep{Pods02,Ma09,Shao15,Chen20}: stronger AML extends the bifurcation period and broadens the initial parameter space favorable for UCXB production.

Observationally, accretion disk winds have been widely recognized as a key component of the accretion–ejection paradigm in XRBs since the late 1990s, following the detection of blueshifted X-ray absorption signatures tracing fast disk outflows \citep{Ueda98}. To date, accretion disk winds have been detected in more than twenty XRB systems, with typical outflow velocities spanning \(100-2000~\rm km~s^{-1}\) \citep[see][for a comprehensive review]{Munoz2026}. These wind signatures preferentially appear in high-inclination systems, implying an equatorial outflow geometry launched perpendicular to the binary rotational axis \citep{Pont12,Higg15}. Early tentative detections have been firmly validated by high-resolution spectroscopic observations with \textit{Chandra} and \textit{XMM-Newton} \citep{Mill06}, while the Resolve microcalorimeter onboard \textit{XRISM} is currently revolutionizing observational capabilities in this field. Despite substantial observational progress, the physical launching mechanisms and long-term evolutionary impacts of disk winds remain largely unconstrained.

Accretion disk winds eject a considerable fraction of the transferred binary mass that would otherwise be accreted onto the compact object, thereby modifying both the global mass budget and AM evolution of the binary system \citep{Lee02,Kose20,Bagl26}. Such winds are ubiquitous across various accreting stellar systems and particularly vigorous in high-accretion-rate regimes, including super-Eddington phases \citep{Knig97,Cico14,Gall16,Kose21,King23}. In the context of XRB evolutionary modeling, the inclusion of disk-wind AML prescriptions substantially alters evolutionary outcomes by reshaping viable initial parameter spaces, modulating mass-transfer rates, modifying orbital evolution, and regulating accretion efficiency. Accordingly, disk winds are not secondary byproducts of accretion but represent a fundamental physical mechanism that governs the long-term evolutionary pathways and observed demographic properties of XRB populations.

Recent analytical modeling by \citet{Gall24} demonstrated that disk-wind-driven AML operates 3–40 times more efficiently than the conventional isotropic re-emission prescription, removing angular momentum far more effectively from the outer accretion disk. This amplified AML accelerates orbital decay and yields significantly tighter final binary separations. Motivated by these theoretical results, we perform the first systematic numerical investigation of disk wind effects on LMXB long-term evolution using detailed stellar evolution simulations. 

This paper is structured as follows: Section \ref{sec:method} introduces our disk-wind model and numerical setup, Section \ref{sec:Results} presents the simulation outcomes, and Sections \ref{sec:Discussions} and \ref{sec:Summary} provide discussion and concluding summaries, respectively.

\section{Method}
\label{sec:method}

\begin{figure*}
\centering
\includegraphics[width=\textwidth,trim={0 0 0 0},clip]{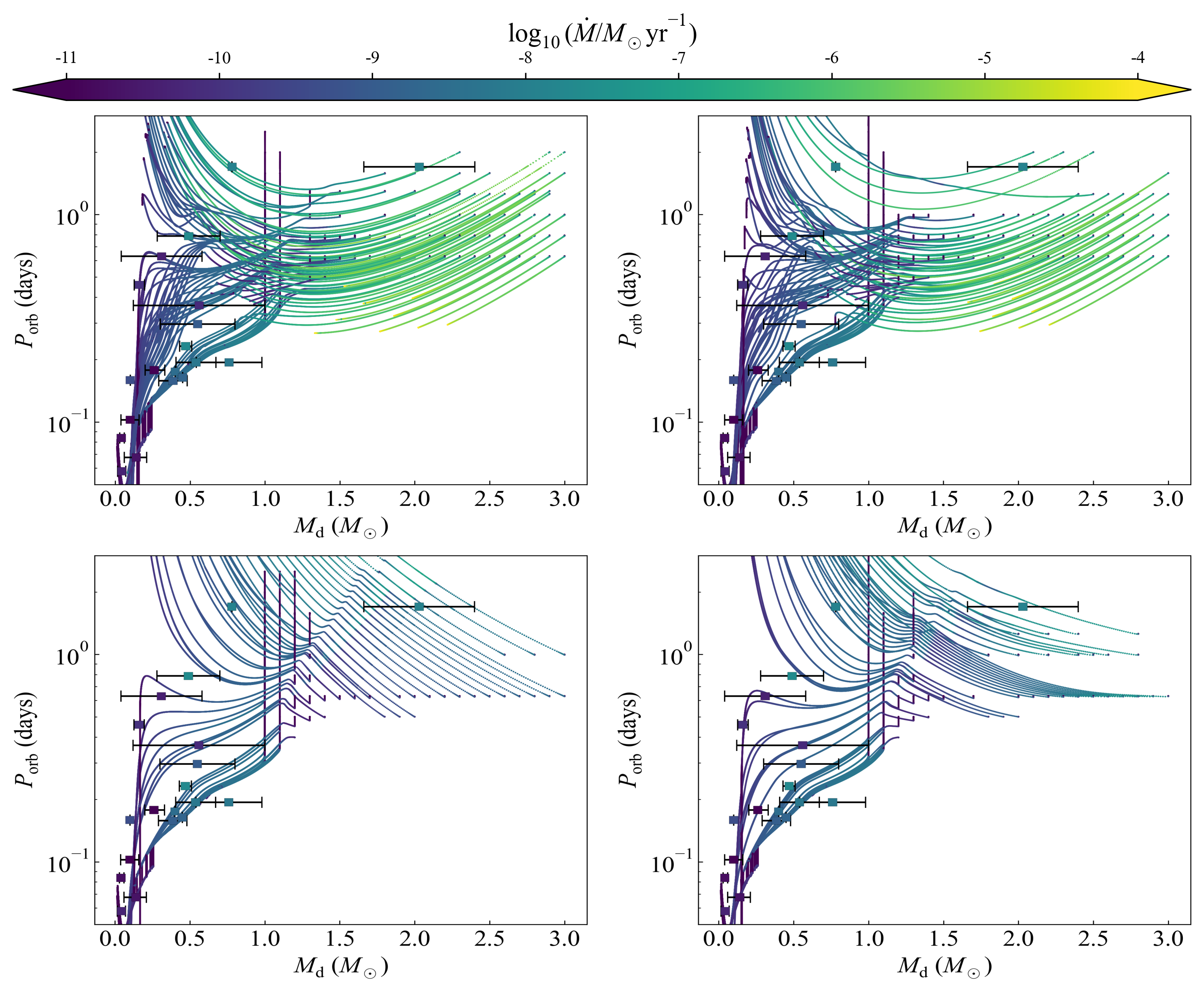}
\caption{Evolutionary tracks of binaries in the orbital-period versus donor-star mass plane. The four panels correspond to different combinations of mass-loss prescriptions and $\beta$: the disk wind model with $\beta$=1.0 (top left) and $\beta$=0.5 (top right), and the standard model with $\beta$=1.0 (bottom left) and $\beta$=0.5 (bottom right).
Observed systems are indicated by symbols with error bars, while the color gradient along each track represents the magnitude of the mass transfer rate.} 
\label{f1}
\end{figure*}

\subsection{Orbital Angular Momentum Evolution}
The orbital angular momentum of a LMXB is given by $J = \mu \Omega a^{2}$, where $\mu = M_{\rm a} M_{\rm d}/(M_{\rm a}+M_{\rm d})$ is the reduced mass, $\Omega$ is the orbital angular velocity, $a$ is the orbital separation, and $M_{\rm a}$ and $M_{\rm d}$ denote the masses of the accretor (compact object) and the donor star, respectively. When the donor fills its Roche lobe, hydrogen-rich material is transferred through the inner Lagrangian point. Combining Kepler's third law ($\Omega^{2} = G(M_{\rm a}+M_{\rm d})/a^{3}$) with angular momentum conservation yields the orbital-period derivative:
\begin{equation}
\frac{\dot P}{P} =3\frac{\dot J}{J}-3\frac{\dot M_{d}}{M_{d}}\left[1-qf-\frac{q(1-f)}{3(1+q)}\right],
\label{e1}
\end{equation}
where \(q \equiv M_{\rm d}/M_{\rm a}\) is the binary mass ratio, \(P = 2\pi/\Omega\) is the orbital period, and \(f\) denotes the mass accretion efficiency onto the compact object. The first term on the right-hand side, which is proportional to \(\dot{J}/J < 0\), acts to shrink the orbit and drives orbital contraction. The second term depends on the negative donor mass-loss rate (\(\dot{M}_{\rm d} < 0\)) and increases \(\dot{P}/P\) when the auxiliary function \(g(q,f) \equiv 1 - qf - q(1-f)/[3(1+q)]\) is positive. The final orbital evolution trend is therefore determined by the competitive balance between these two opposing terms.

The total angular momentum loss rate of the binary is decomposed as \(\dot{J} = \dot{J}_{\rm gr} + \dot{J}_{\rm ml} + \dot{J}_{\rm mb}\), corresponding to contributions from gravitational wave radiation, mass loss, and magnetic braking, respectively. Mass transfer in LMXBs is intrinsically non-conservative. In this work, the mass accretion rate onto the compact object is capped at the Eddington limit, such that \(\dot{M}_{\rm a} = \min(-f\dot{M}_{\rm d}, \dot{M}_{\rm Edd})\). We adopt a canonical Eddington accretion rate \(\dot{M}_{\rm Edd} = 1.5\times10^{-8}\,M_\odot\,\rm yr^{-1}\) for a $1.4\,M_\sun$ neutron star (NS) accretor. The excess transferred mass that cannot be accreted is ejected from the binary system at a rate \(\dot{M}_{\rm w} = -\dot{M}_{\rm d} - \dot{M}_{\rm a}\).

In the standard AML prescription adopted for comparison, the ejected outflow is treated as fast, isotropic wind originating near the accretor, which carries away the specific orbital angular momentum of the compact object:
\begin{equation}
\dot{J}_{\rm iso} = \dot{M}_{\rm w}\left(\frac{\dot{M}_{\rm d}}{\dot{M}_{\rm a}+\dot{M}_{\rm d}}\right)^{2}a^{2}\Omega.
\label{eq:jiso}
\end{equation}

\begin{figure*}
\centering
\includegraphics[width=\textwidth,trim={0 0 0 0},clip]{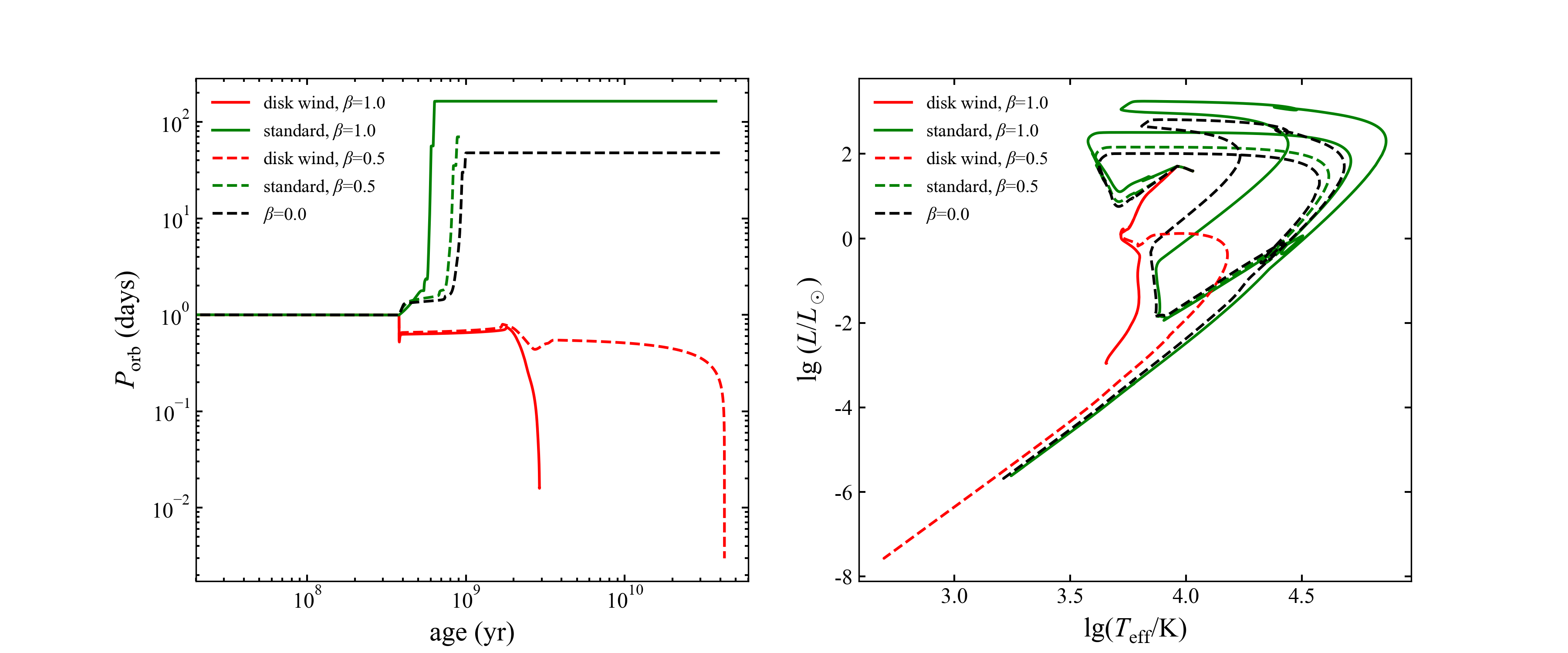}
\caption{Representative evolutionary tracks for systems with $M_{\rm d,i}=2.5~M_\odot$ and $P_{\rm i}=1.0~\rm day$, under varying $\beta$ and mass-loss prescriptions. The left panel illustrates the evolution of $P_{\rm orb}$ as a function of age, while the right panel displays the corresponding trajectories in the Hertzsprung–Russell (H–R) diagram. Different line styles and colors denote distinct combinations of $\beta$ values and mass-loss models, as indicated in the legend.} 
\label{f2}
\end{figure*}

\subsection{Disk-Wind Model}
\label{subsec:diskwind}

We adopt a radially dependent disk-wind mass-loss profile following a power-law form \(\dot{\sigma}_{\rm w} \propto r^{\xi}\), where \(\xi\) is the dimensionless mass-ejection index \citep{Ferr95,Blan99,Blan04}. Larger \(\xi\) values concentrate mass ejection toward the outer disk regions. Consistent with observational constraints and numerical simulations \citep{McKi12,Chak16,Fuku21,Toma23,Mani24}, \(\xi\) typically ranges from 0.3 to 0.6 for XRB disk winds. The total wind mass-loss rate integrated over the entire disk surface is given by \citep{Gall24}:
\begin{equation}
\dot{M}_{\rm w} = \int_{0}^{2\pi}\int_{r_{\rm in}}^{r_{\rm out}} \dot{\sigma}_{\rm w}\,r\,dr\,d\phi,
\label{eq:mdotw}
\end{equation}
where the radius-dependent surface mass-loss density reads:
\begin{equation}
\dot{\sigma}_{\rm w} = \frac{\xi \dot{M}_{\rm w}}{2\pi r_{\rm out}^{2}}\frac{1}{1-(r_{\rm in}/r_{\rm out})^{\xi}}\left(\frac{r}{r_{\rm out}}\right)^{\xi-2}.
\label{eq:sigma}
\end{equation}
Here, the outer disk radius is set to \(r_{\rm out} = 0.75\,r_{\rm RL}\), with \(r_{\rm RL}\) denoting the RL radius of the NS accretor. The inner launching radius of the disk wind is defined as:
\begin{equation}
r_{\rm in} = (1-\beta)^{1/\xi}\,r_{\rm out},
\label{eq:rin}
\end{equation}
where \(\beta \equiv -\dot{M}_{\rm w}/\dot{M}_{\rm d}\) quantifies the fraction of transferred donor mass ejected via disk winds. For the limiting case \(\beta = 1.0\), corresponding to fully non-conservative mass transfer, \(r_{\rm in}\) is restricted to either the magnetospheric radius or the NS surface radius.

The total angular momentum loss rate induced by disk winds is obtained by integrating the specific angular momentum of ejected gas across the wind launching region:
\begin{equation}
\dot{J}_{\rm disk} = \int_{0}^{2\pi}\int_{r_{\rm in}}^{r_{\rm out}} \dot{\sigma}_{\rm w}\,h(r,\phi)\,r\,dr\,d\phi,
\label{eq:jdisk_int}
\end{equation}
where \(h(r,\phi) = |v_{\rm d}|r + |v_{\rm orb}|R - (|v_{\rm d}|R + |v_{\rm orb}|r)\cos\phi\) describes the specific angular momentum of a fluid element launched at disk radius \(r\) and azimuthal angle \(\phi\). Substituting the surface mass-loss profile and performing full integration over the disk surface yield the analytical expression for disk-driven AML \citep{Gall24}:
\begin{equation}
\begin{array}{r@{}l}
\dot{J}_{\rm disk} ={} & \dot{M}_{\rm w} \bigg\{ \frac{\xi}{\xi+1/2}\sqrt{GM_{\rm d}r_{\rm out}} \left[\frac{1-(r_{\rm in}/r_{\rm out})^{\xi+1/2}}{1-(r_{\rm in}/r_{\rm out})^{\xi}}\right] \\[3ex]
 & \displaystyle + \left(\frac{\dot{M}_{\rm d}}{\dot{M}_{\rm a}+\dot{M}_{\rm d}}a\right)^{2}\Omega \bigg\}.
\end{array}
\label{eq:jdisk}
\end{equation}
In this formulation, \(\xi \rightarrow 1\) concentrates mass ejection at the outermost disk, maximizing the specific angular momentum carried away by winds. In the flat wind limit \(\xi = 0\), the disk-wind AML solution reduces exactly to the standard isotropic ejection result, \(\dot{J}_{\rm disk} = \dot{J}_{\rm iso}\).

\subsection{Stellar Evolution Code and Model Setup}
We perform binary evolution simulations using the Modules for Experiments in Stellar Astrophysics (MESA, version r24.08.1) \citep{paxt11,paxt13,paxt15,paxt18,paxt19}. The NS is modeled as a point mass with an initial mass of \(1.4\,M_\odot\). The donor star is initialized as a solar-metallicity MS star (\(X=0.70\), \(Y=0.28\), \(Z=0.02\)) in a circular binary orbit. Each simulation is evolved until the system age exceeds the Hubble time (\(1.4\times10^{10}\,\rm yr\)) or the code reaches its minimum adaptive time-step limit.

We construct a grid of binary models covering initial donor masses \(M_{\rm d,i} = 1.0-3.0\,M_\odot\) with uniform steps of \(0.1\,M_\odot\), and initial orbital periods spanning \(\log_{10}(P_{\rm i}/\rm day) = -0.5\) to \(0.5\) in increments of 0.1. Three ejection fraction values are adopted, \(\beta = 0.5, 0.8, 1.0\), to quantify the dependence of evolutionary outcomes on wind mass-loss strength. For all disk-wind models, we fix the ejection index to \(\xi = 0.5\), which lies within the observationally and theoretically preferred range.

\begin{figure}[htbp]
\centering
\subfigure{
\includegraphics[width=1.15\linewidth]{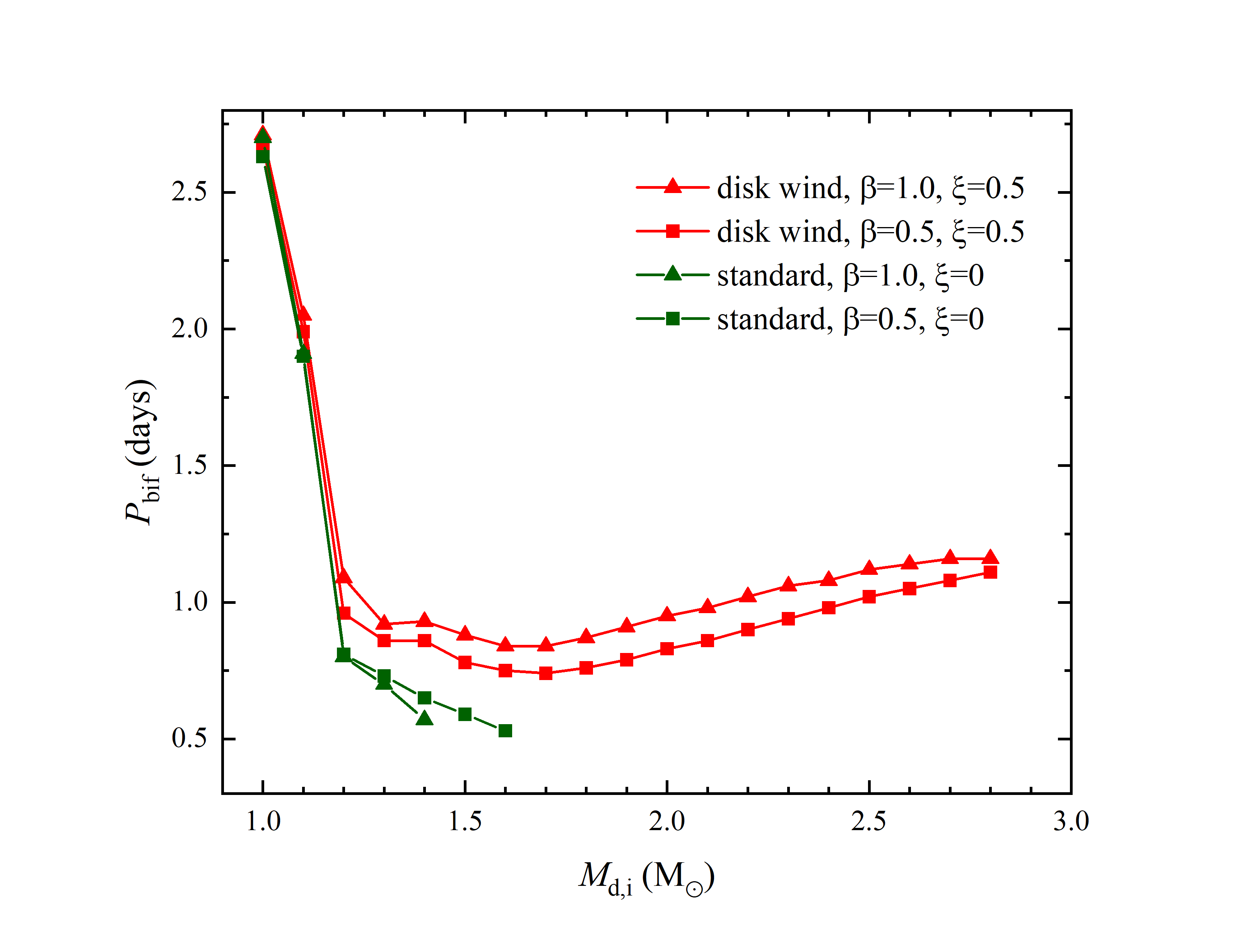} 
}
\caption{The bifurcation periods $P_{\rm bif}$ for the disk wind and standard modeles with different values of $\beta$.}
\label{f3}
\end{figure}

\section{Results}
\label{sec:Results}

Accretion disk winds deliver substantially more efficient AML than conventional isotropic re-emission. Accordingly, binary systems evolving under identical initial conditions undergo stronger orbital contraction when disk-wind AML is incorporated. We test this physical prediction via comprehensive MESA binary evolution simulations, performing direct comparative analyses between disk-wind and standard isotropic AML prescriptions.

\begin{figure*}[htbp]
    \centering
    \subfigure{
        \includegraphics[width=0.48\linewidth]{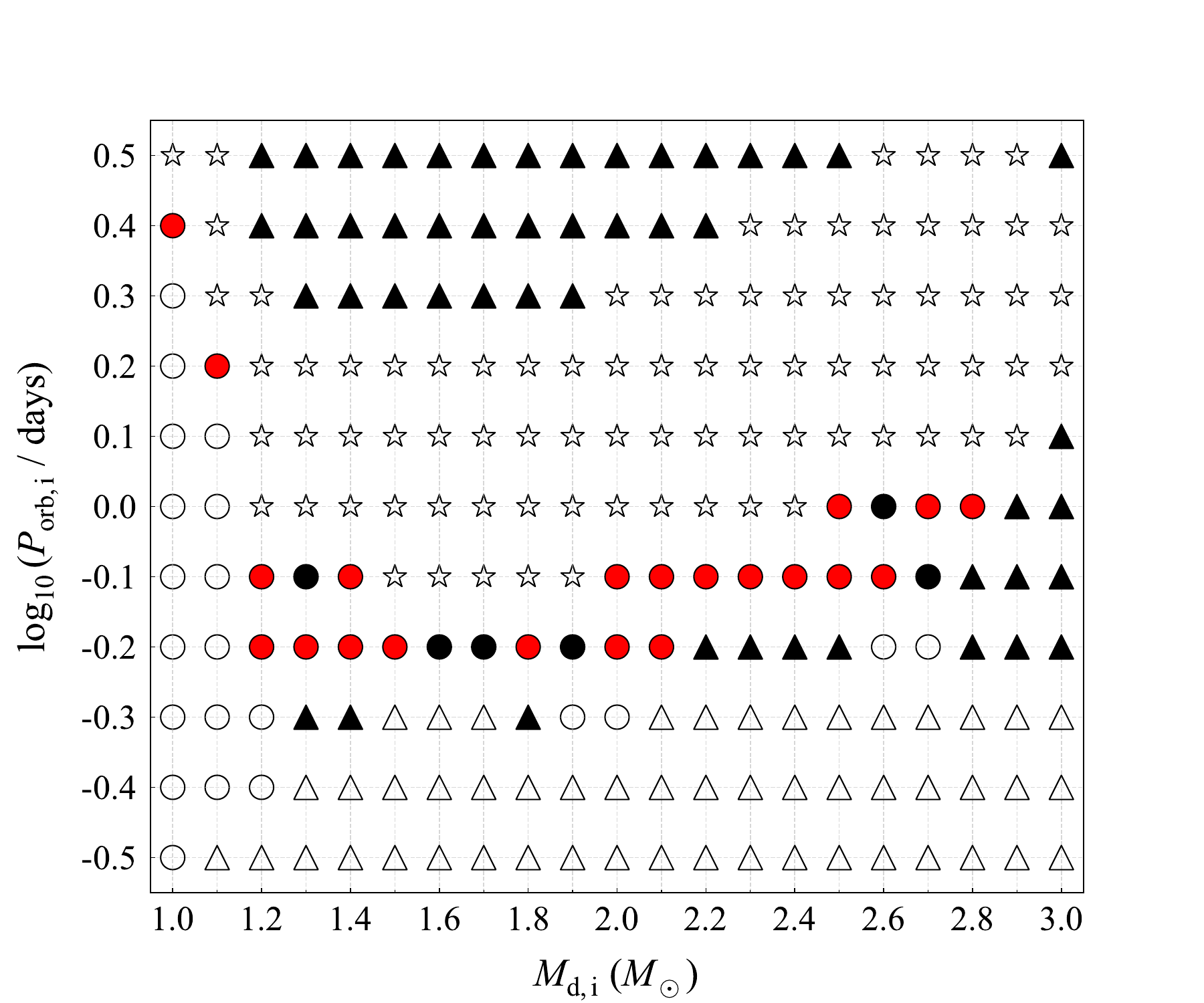} 
        \label{f4a}
    }
    \subfigure{
        \includegraphics[width=0.48\linewidth]{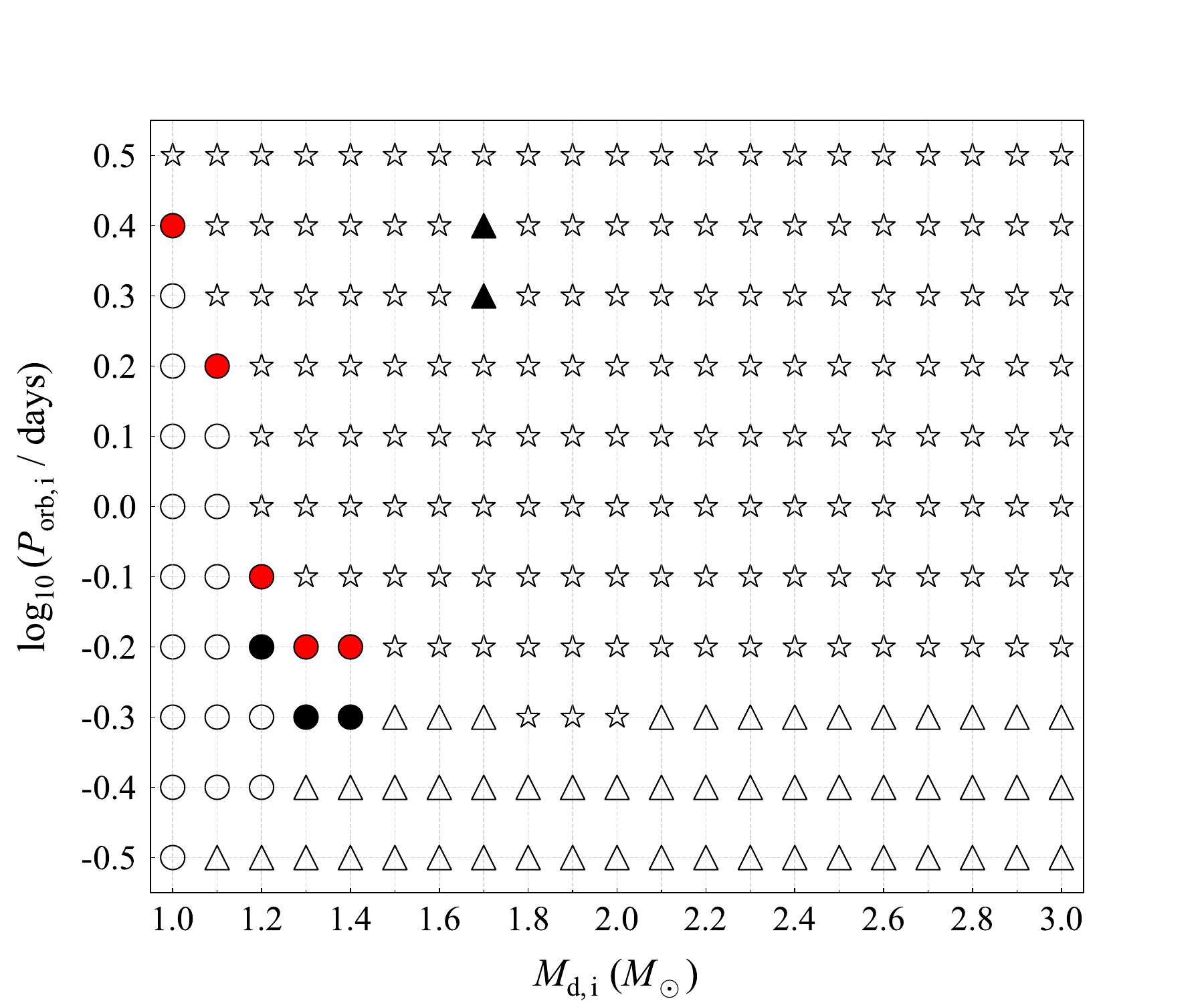}
        \label{f4b}
    }

\caption{Parameter spaces distribution for the formation of ultrashort-period systems via binary evolution in accretion disk wind model (left) and standard model (right) for $\beta=0.5$. Solid red circles represent UCXB progenitors with $P_{\rm f} < 0.042$ day. Solid black circles denote systems with helium-core donors residing in the period range $0.042~\rm day < P_{\rm f} < 0.375$ day, while open circles mark systems within the same period range without a well-defined helium core. Open pentagrams indicate wide-orbit systems with $P_{\rm f} > 0.375$ day. Open triangles correspond to models terminated by initial numerical overflow, and solid black triangles denote systems that retain substantial donor mass ($M_{\rm d} > 0.6\,M_\odot$) at the end of the simulation runtime.
} 
\label{f4}
\end{figure*}

\begin{figure*}[htbp]
    \centering
    \subfigure{
        \includegraphics[width=0.48\linewidth]{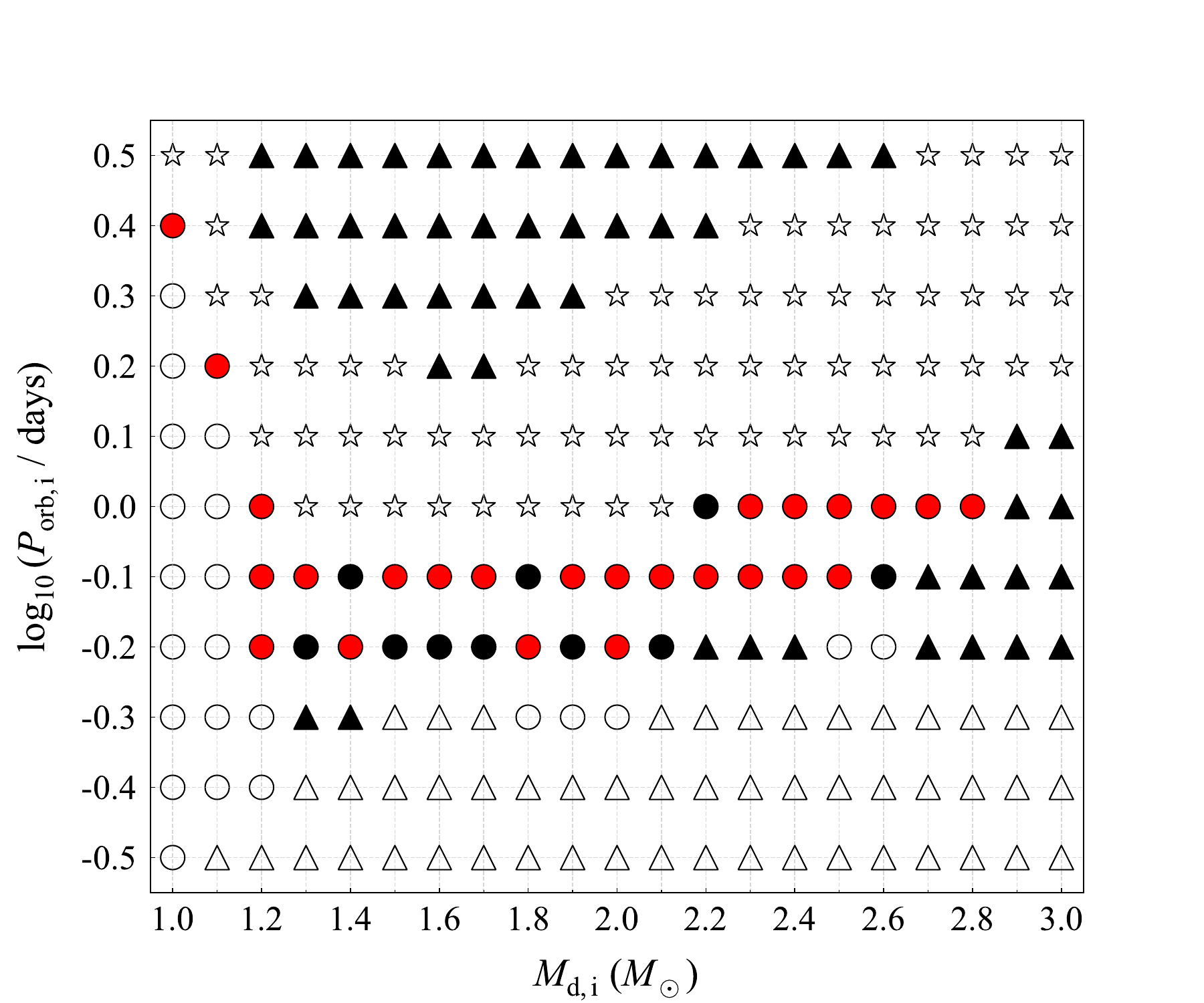} 
        \label{f5a}
    }
    \subfigure{
        \includegraphics[width=0.48\linewidth]{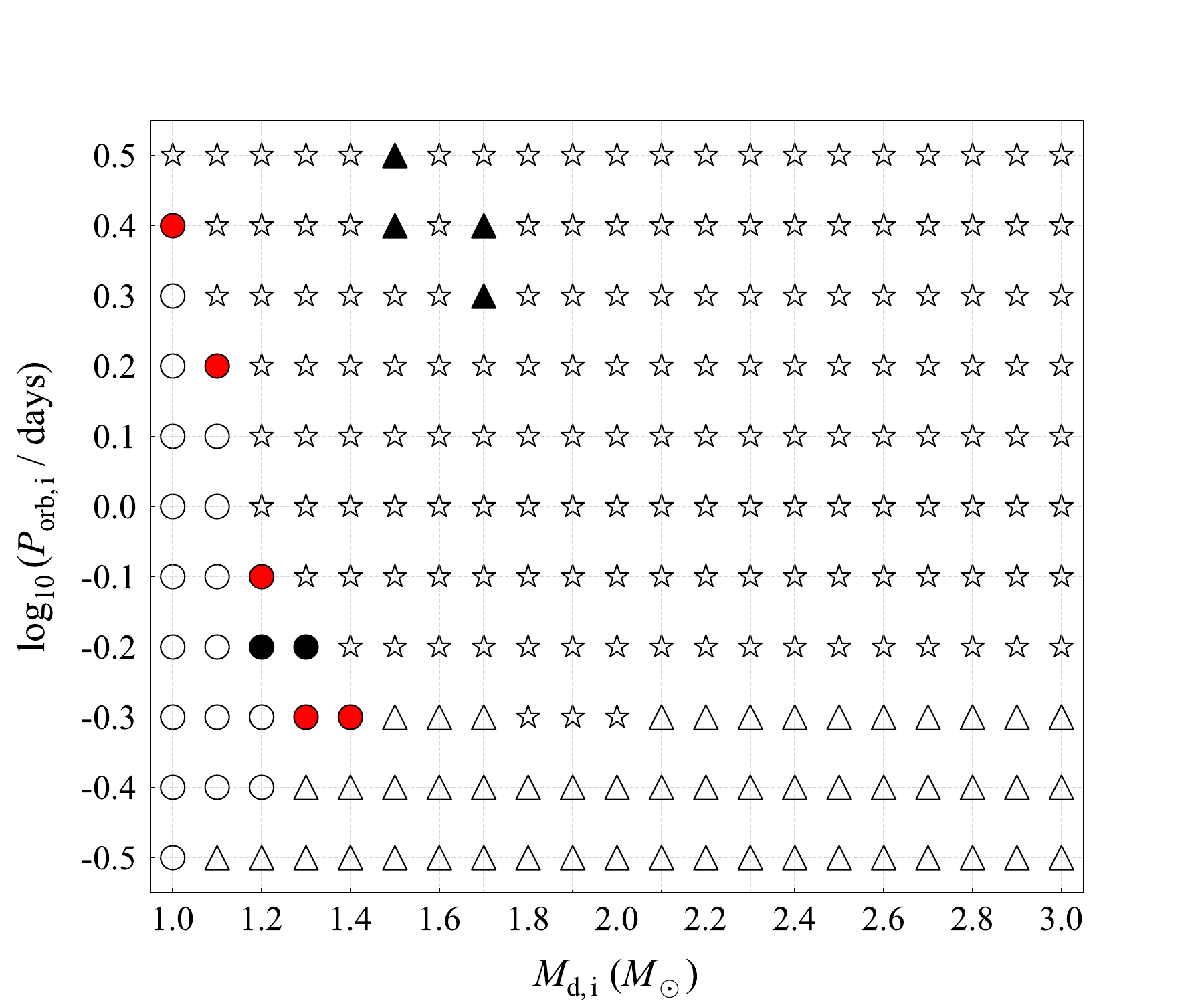}
        \label{f5b}
    }

\caption{Same as Figure \ref{f4}, but for $\beta=1.0$.} 
\label{f5}
\end{figure*}

\subsection{Orbital Evolution of NS LMXBs}
\label{subsec:orbital}

Figure \ref{f1} displays evolutionary tracks in the orbital period–donor mass plane for four model setups, covering two distinct mass-loss prescriptions (disk wind and standard isotropic ejection) and two adopted values of the wind ejection parameter \(\beta\). Observed persistent and transient NS LMXBs from the compilation of \citet{Van19a} are overplotted for comparison.

For systems hosting relatively massive initial donors (\(M_{\rm d,i} \gtrsim 1.5\,M_\odot\)), evolutionary tracks predicted by the disk-wind models (upper panels) differ markedly from those of the standard isotropic models (lower panels). In the disk-wind framework, binaries first enter an early phase of rapid mass transfer. The amplified AML efficiency drives prominent orbital shrinkage, while subsequent orbital adjustment (either expansion or contraction) is governed by the structural evolution of the donor star as its mass decreases to \(1.0-1.5\,M_\odot\). In contrast, the standard prescription yields systematically suppressed mass-transfer rates and monotonic orbital expansion throughout the entire evolutionary sequence. For low-mass initial donors (\(M_{\rm d,i} \sim 1.0\,M_\odot\)), the predictions of the two model frameworks converge closely. The nearly vertical track morphology indicates that orbital decay is predominantly driven by gravitational wave radiation prior to the onset of RLOF.

In the idealized limiting case of fully conservative accretion (\(\dot{M}_{\rm a} = -\dot{M}_{\rm d}\), corresponding to \(\beta=0\)) and zero net angular momentum loss, orbital shrinkage is theoretically expected for donor-dominated binaries (\(M_{\rm d} > M_{\rm a}\)). However, standard-model calculations presented in Figure \ref{f1} show clear orbital expansion even for systems with \(M_{\rm d} > M_{\rm a}\) at \(\beta = 0.5\) and \(1.0\). This discrepancy originates from the positive value of the auxiliary function \(g(q,f)\) under these configurations, which allows the mass-loss term in Equation~(\ref{e1}) to dominate orbital dynamics and produce net orbital expansion during RLOF-driven mass transfer.

Figure \ref{f2} presents fiducial evolutionary tracks for a representative binary setup with \(M_{\rm d,i}=2.5\,M_\odot\) and \(P_{\rm i}=1.0\) day, computed with different mass-loss prescriptions and \(\beta\) values. In the left panel, disk-wind models (red lines) produce substantial orbital period reduction over evolutionary time. The strongest orbital contraction occurs for the \(\beta=1.0\) disk-wind case (solid red), yielding an ultra-short final orbital period of \(P_{\rm f}=0.016\) day. The \(\beta=0.5\) disk-wind model (dashed red) exhibits intermediate evolutionary behavior, with moderate orbital decay terminating at \(P_{\rm f}=0.003\) day. The shorter final period at lower \(\beta\) arises from prolonged stable mass-transfer phases, which enable the binary to evolve into a more compact orbital configuration. By comparison, standard isotropic re-emission models (green lines) and the fully conservative \(\beta=0\) setup (black dashed) exhibit persistent orbital expansion, reaching final periods of 164, 70, and 48 days, respectively. The corresponding Hertzsprung–Russell (HR) evolutionary sequences in the right panel demonstrate that disk-wind-regulated systems undergo rapid reductions in stellar luminosity and effective temperature, consistent with their accelerated orbital decay, whereas standard-model systems retain significantly higher luminosity at late evolutionary stages.

\begin{figure*}[htbp]
    \centering
    \subfigure{
        \includegraphics[width=0.45\linewidth]{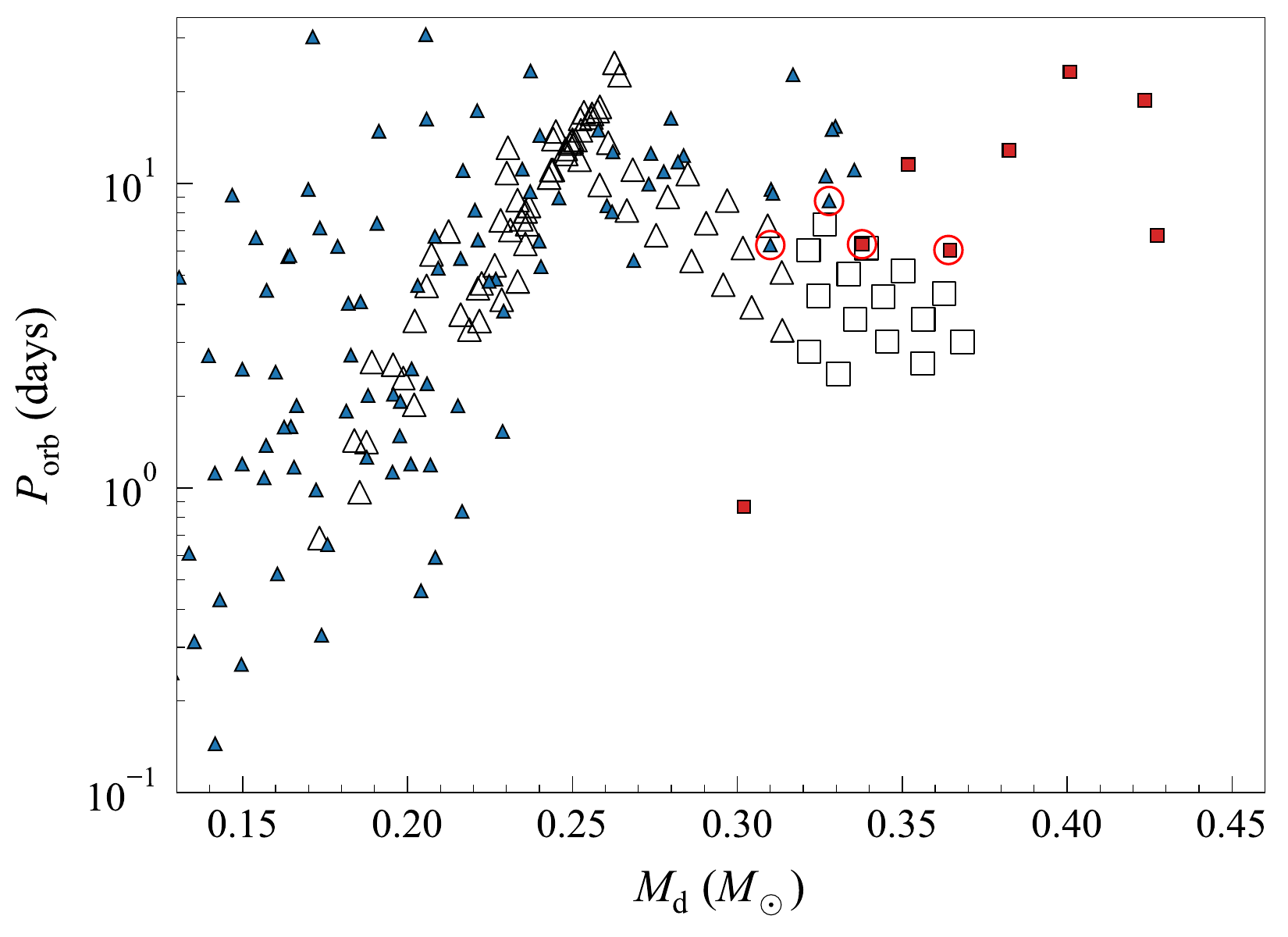} 
        \label{f6a}
    }
    \subfigure{
        \includegraphics[width=0.45\linewidth]{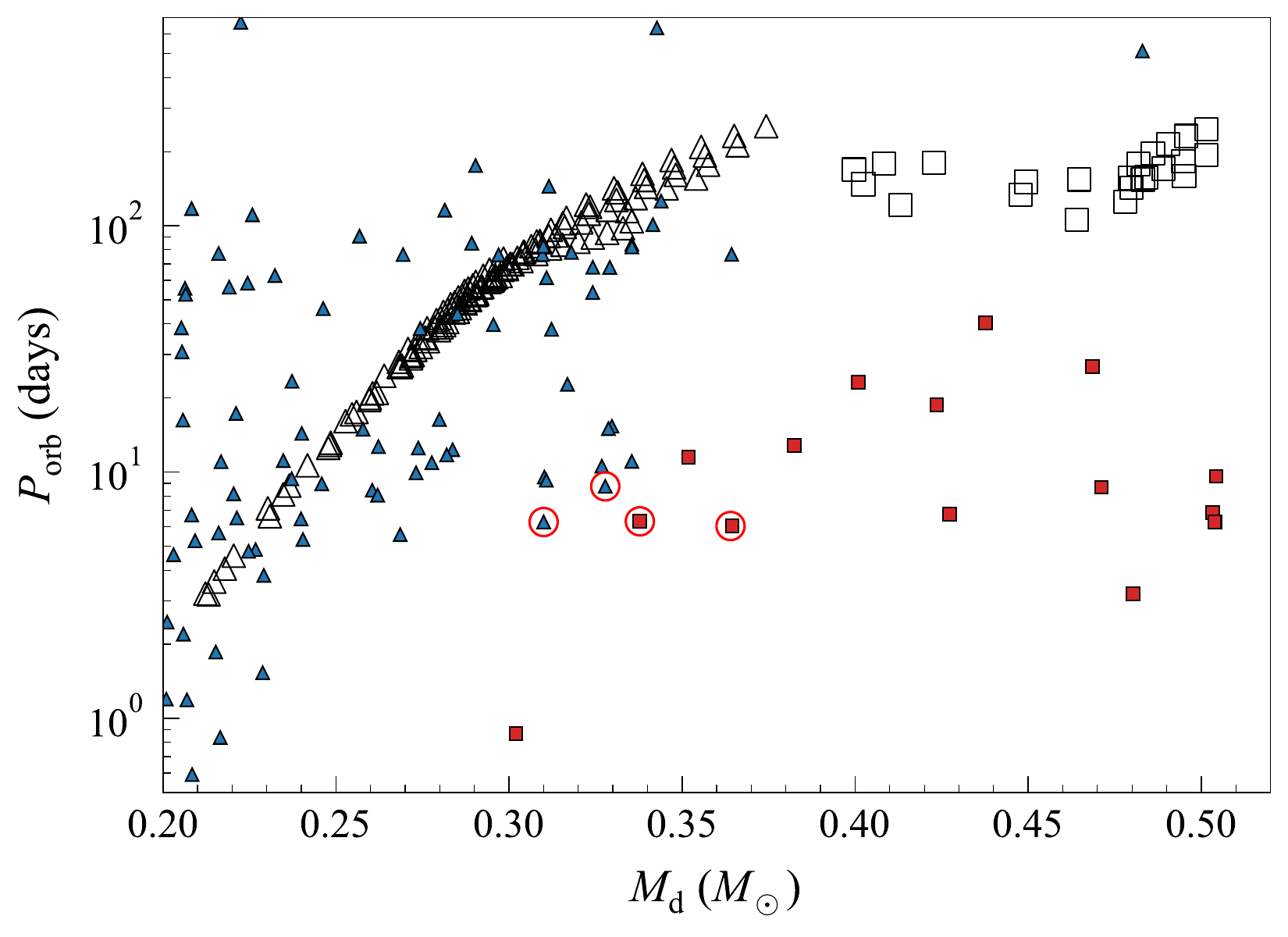}
        \label{f6b}
    }

\caption{The $P_{\rm orb,f}$--$M_{\rm d,f}$ distribution for detached binaries formed in our simulations with $\beta=0.5$. The left panel shows results from the disk-wind model, while the right panel shows results from the standard model. 
Note that the range of orbital periods covered in the right panel is significantly broader than in the left panel.
Hollow triangles and squares represent systems containing He WD and CO WD companions, respectively.
Solid blue triangles and red squares denote observed circular-orbit pulsar binaries from the ATNF Pulsar Catalog, \url{http://www.atnf.csiro.au/research/pulsar/psrcat} (v2.8.1; \cite{Manc05}), with He WD and CO WD companions\textbf{, respectively}.
The four sources highlighted by red circles are, from left to right, PSRs J1811$-$2405, J1125$-$6014, J1603$-$7202, and J1946$+$0904\_P.
The companion masses are estimated assuming an orbital inclination of $i=60^{\circ}$, except for PSR J1811$-$2405, in which companion mass is estimated to be $0.31\,M_\odot$ from Shapiro delay measurement \citep{Ng20}.
} 
\label{f6}
\end{figure*}

\begin{figure*}[htbp]
    \centering
    \subfigure{
        \includegraphics[width=0.45\linewidth]{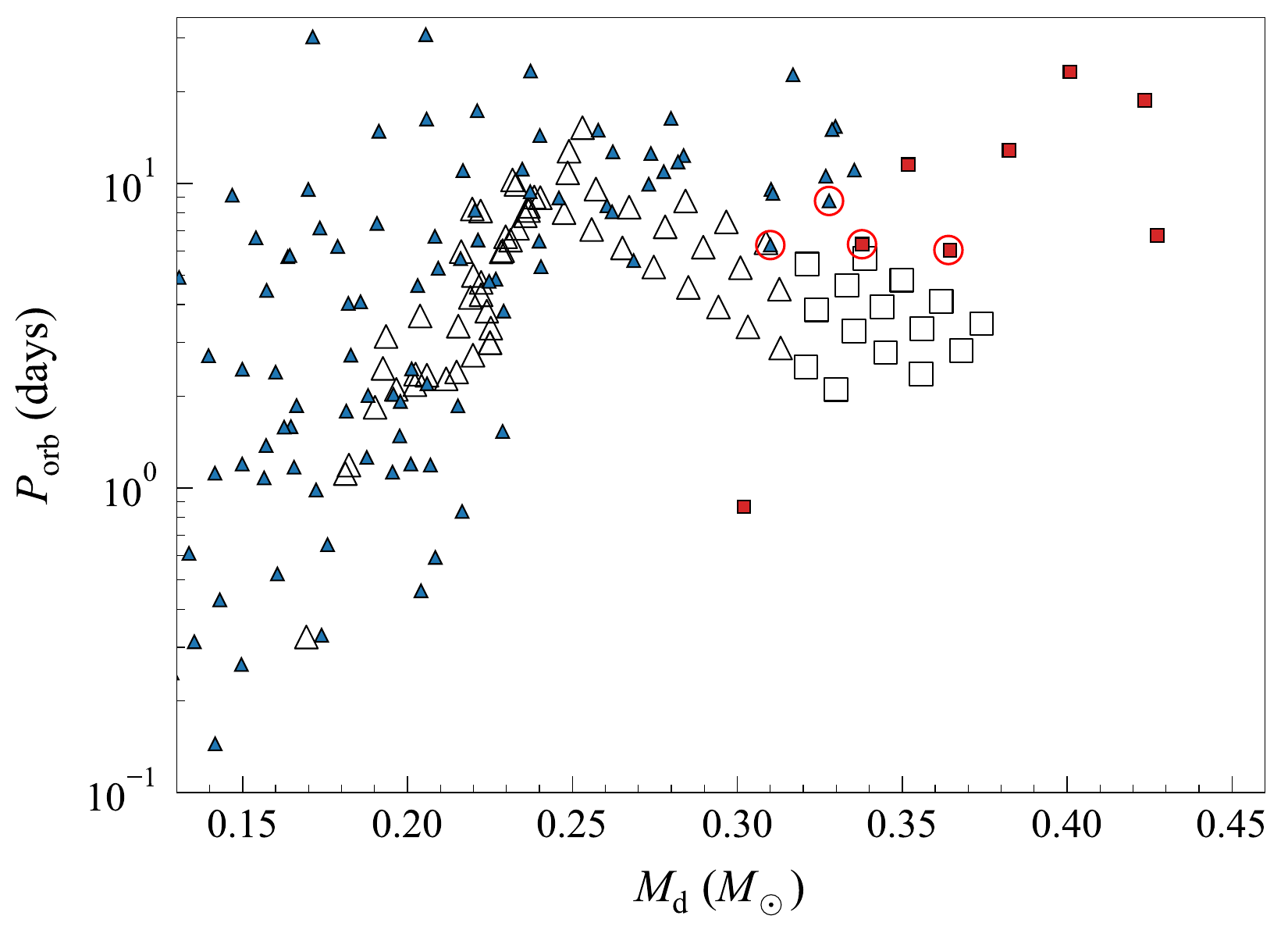} 
        \label{f7a}
    }
    \subfigure{
        \includegraphics[width=0.45\linewidth]{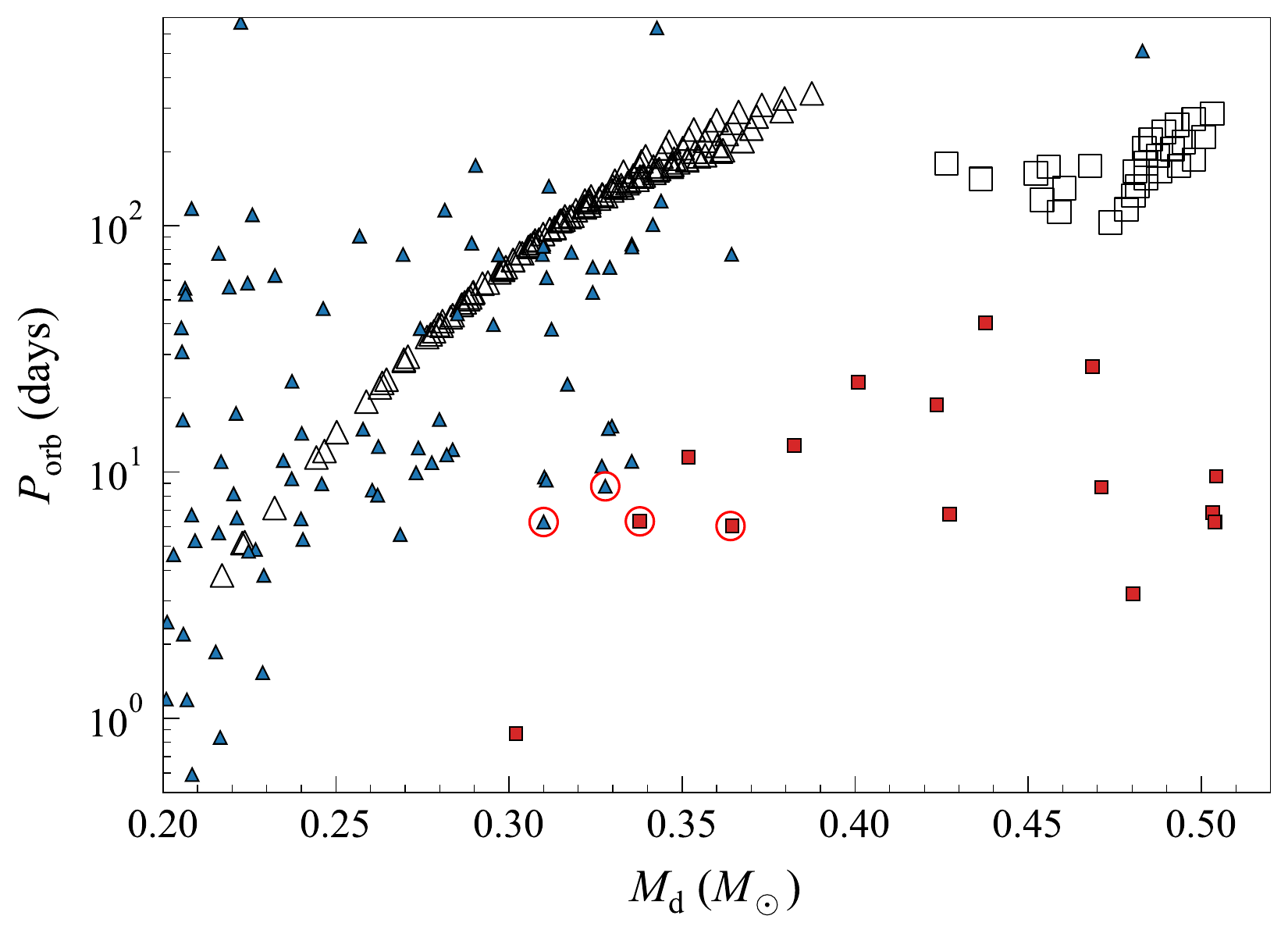}
        \label{f7b}
    }

\caption{Same as Figure \ref{f6}, but for $\beta=1.0$}
\label{f7}
\end{figure*}

\subsection{Influence on the Bifurcation Periods}
Figure \ref{f3} summarizes the derived bifurcation period \(P_{\rm bif}\) as a function of initial donor mass \(M_{\rm d,i}\) across all model configurations. For standard isotropic re-emission models, valid \(P_{\rm bif}\) solutions cannot be obtained for high initial donor masses, including \(M_{\rm d,i} > 1.4\,M_\odot\) at \(\beta=1.0\) and \(M_{\rm d,i} > 1.6\,M_\odot\) at \(\beta=0.5\). Such massive initial donors overflow their RLs immediately, preventing standard isolated binary evolutionary pathways and valid bifurcation period calibration.

Our simulation results confirm that disk-wind models systematically produce longer bifurcation periods than the standard isotropic prescription. This outcome demonstrates that disk-wind-enhanced AML broadens the initial parameter space favorable for UCXB formation. All four model configurations converge to an identical bifurcation period of \(P_{\rm bif} \approx 2.6\) days at \(M_{\rm d,i}=1.0\,M_\odot\), followed by a sharp drop in \(P_{\rm bif}\) at \(M_{\rm d,i}=1.2\,M_\odot\). For disk-wind models with \(M_{\rm d,i} > 1.7\,M_\odot\), \(P_{\rm bif}\) increases positively with initial donor mass. Notably, the \(\beta\)-dependent trends differ fundamentally between the two frameworks: larger \(\beta\) values extend \(P_{\rm bif}\) in disk-wind scenarios, while the standard model exhibits the opposite correlation, highlighting distinct AML scaling behaviors driven by different mass-loss geometries.

\section{Discussion and comparison with observations}
\label{sec:Discussions}

Figures \ref{f4} and \ref{f5} summarize the accessible initial parameter spaces for binary systems evolved under the disk-wind and standard isotropic prescriptions for $\beta=0.5$ and $1.0$. We categorize final evolutionary outcomes based on the terminal orbital period $P_{\rm f}$ and remnant donor properties. Solid red circles represent UCXB progenitors with $P_{\rm f} < 0.042$ day (i.e., 1 hour). Solid black circles denote systems with helium-core donors residing in the period range $0.042~\rm day < P_{\rm f} < 0.375$ day, while open circles mark systems within the same period range without a well-defined helium core. Open pentagrams indicate wide-orbit systems with $P_{\rm f} > 0.375$ day. Open triangles correspond to models terminated by initial numerical overflow, and solid black triangles denote systems that retain substantial donor mass ($M_{\rm d} > 0.6\,M_\odot$) at the end of the simulation runtime.

Our simulation results demonstrate that disk-wind AML substantially expands the initial parameter space capable of producing UCXB systems. Efficient angular momentum extraction via disk winds drives rapid orbital shrinkage during mass transfer, which promotes dynamically active mass transfer and facilitates the formation of ultra-compact configurations. In contrast, standard isotropic AML produces weak orbital decay and net orbital expansion across most of our parameter grid, leading predominantly to wide-orbit, detached binary remnants.

Simulations terminating at large donor masses (solid black triangles, $M_{\rm d} > 0.6\,M_\odot$) cease evolution owing to two distinct physical and numerical mechanisms that depend on the initial donor mass. For high-mass progenitors with $M_{\rm d,i}=2.9$–$3.0\,M_\odot$, mass-transfer rates exceed $10^{-4}\,M_\odot\,\rm yr^{-1}$, inducing dynamical instability that terminates binary evolution. For intermediate progenitors with $M_{\rm d,i} \le 2.5\,M_\odot$, termination arises from numerical limitations: extreme AML magnitudes produce exceedingly fast orbital evolution, exceeding the maximum iterative convergence capacity of the MESA solver.

\begin{figure*}[htbp]
    \centering
    \subfigure{
        \includegraphics[width=0.45\linewidth]{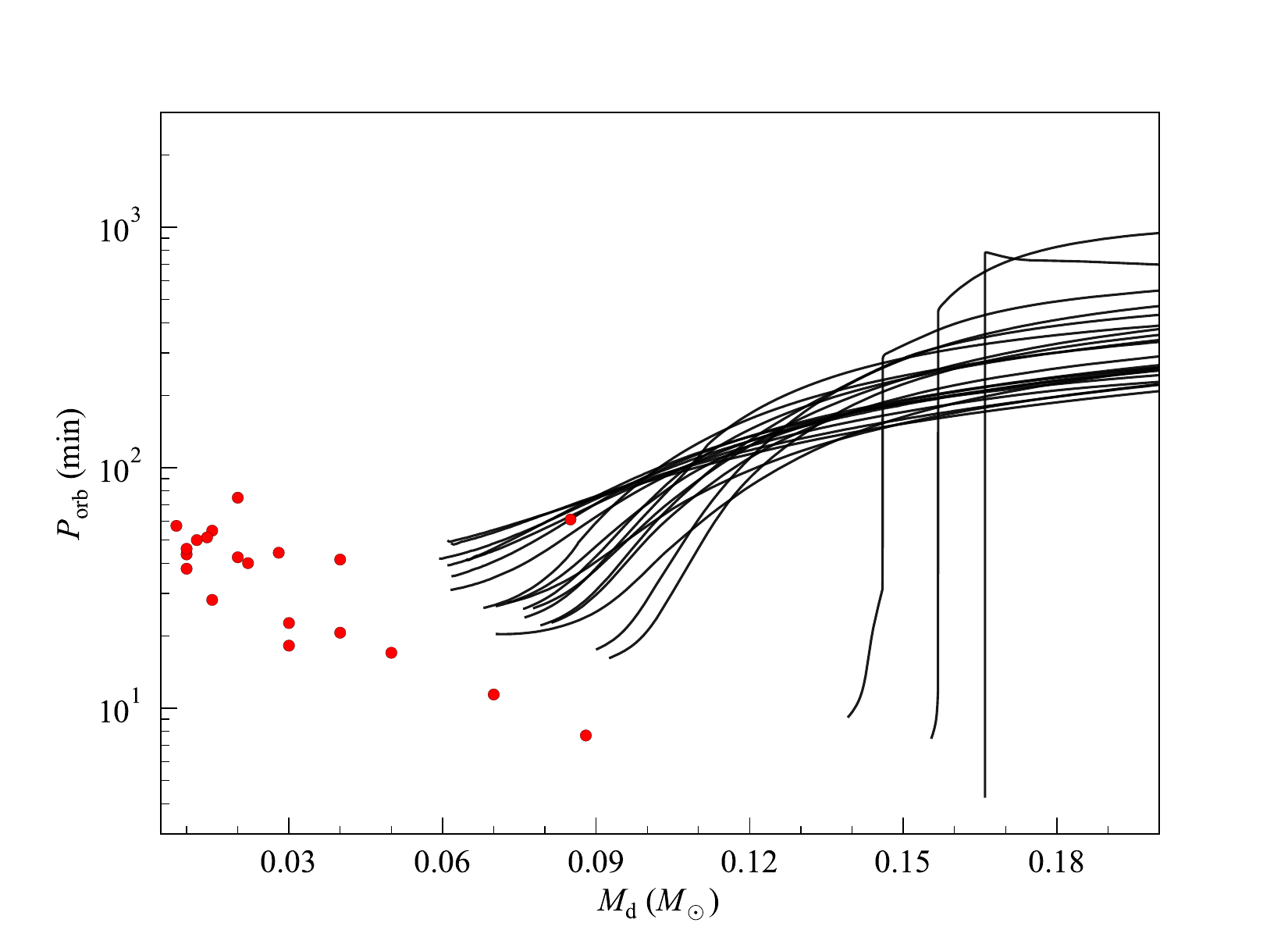} 
        \label{f8a}
    }
    \subfigure{
        \includegraphics[width=0.45\linewidth]{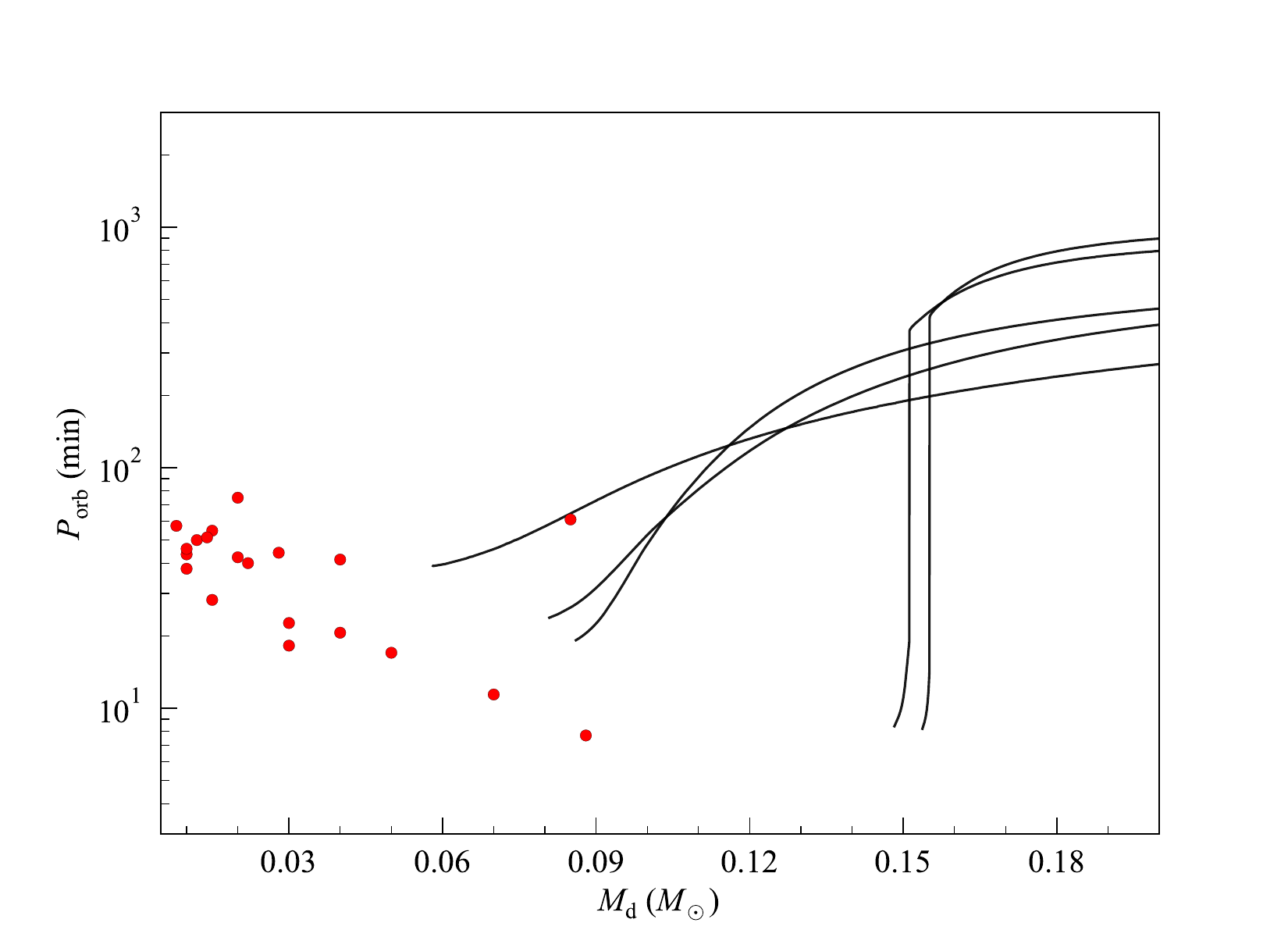}
        \label{f8b}
    }

\caption{$P_{\rm orb} $- $M_{\rm d}$ for binaries with $P_{\rm orb,f}<0.042~\rm days$ formed in our simulations with $\beta=0.5$. The left panel shows results from the disk model, while the right panel displays results from the standard model. The data for the solid red points are adopted from Table 1 of \cite{Wang26}.}
\label{f8}
\end{figure*}

\begin{figure*}[htbp]
    \centering
    \subfigure{
        \includegraphics[width=0.45\linewidth]{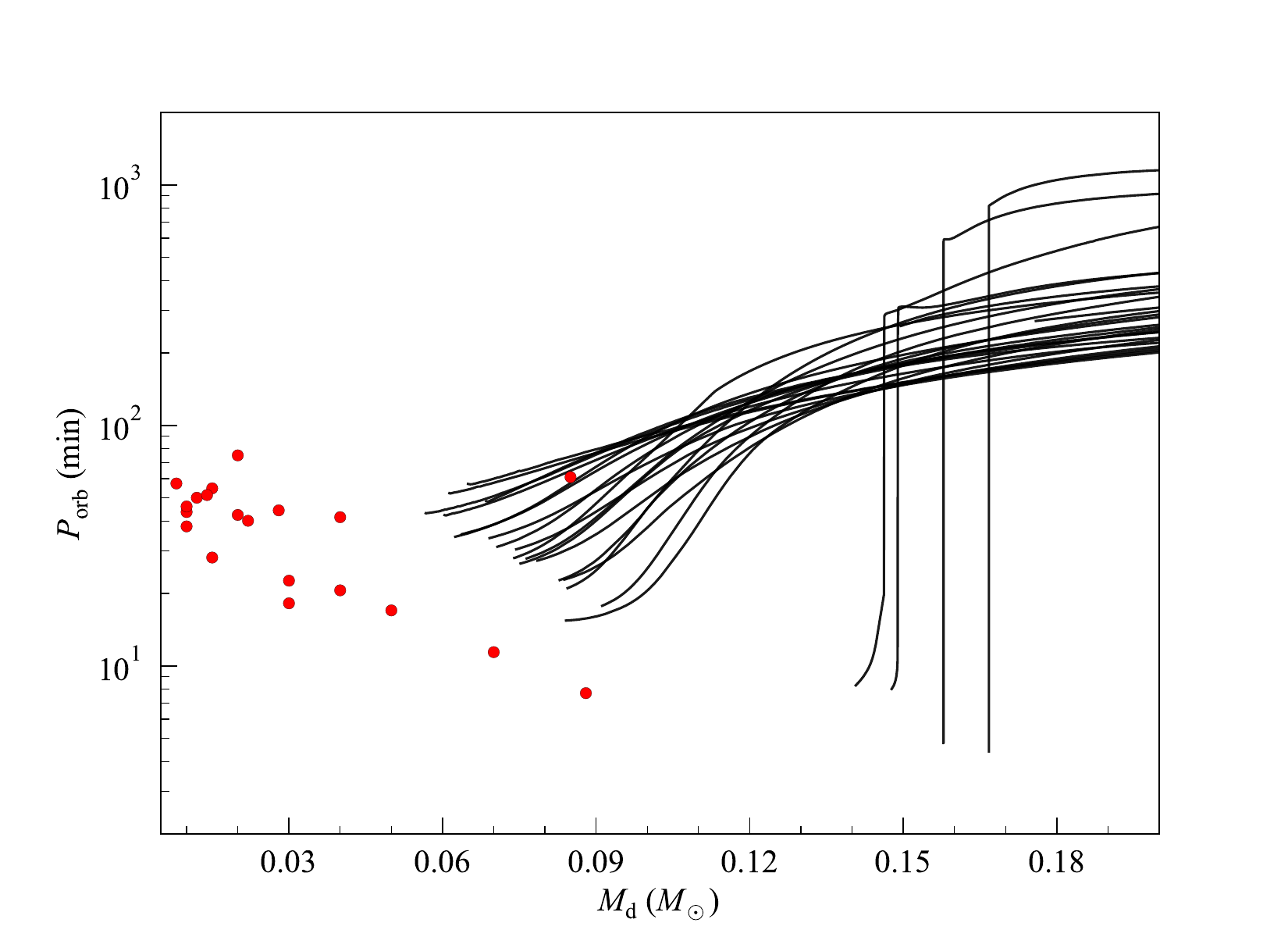} 
        \label{f9a}
    }
    \subfigure{
        \includegraphics[width=0.45\linewidth]{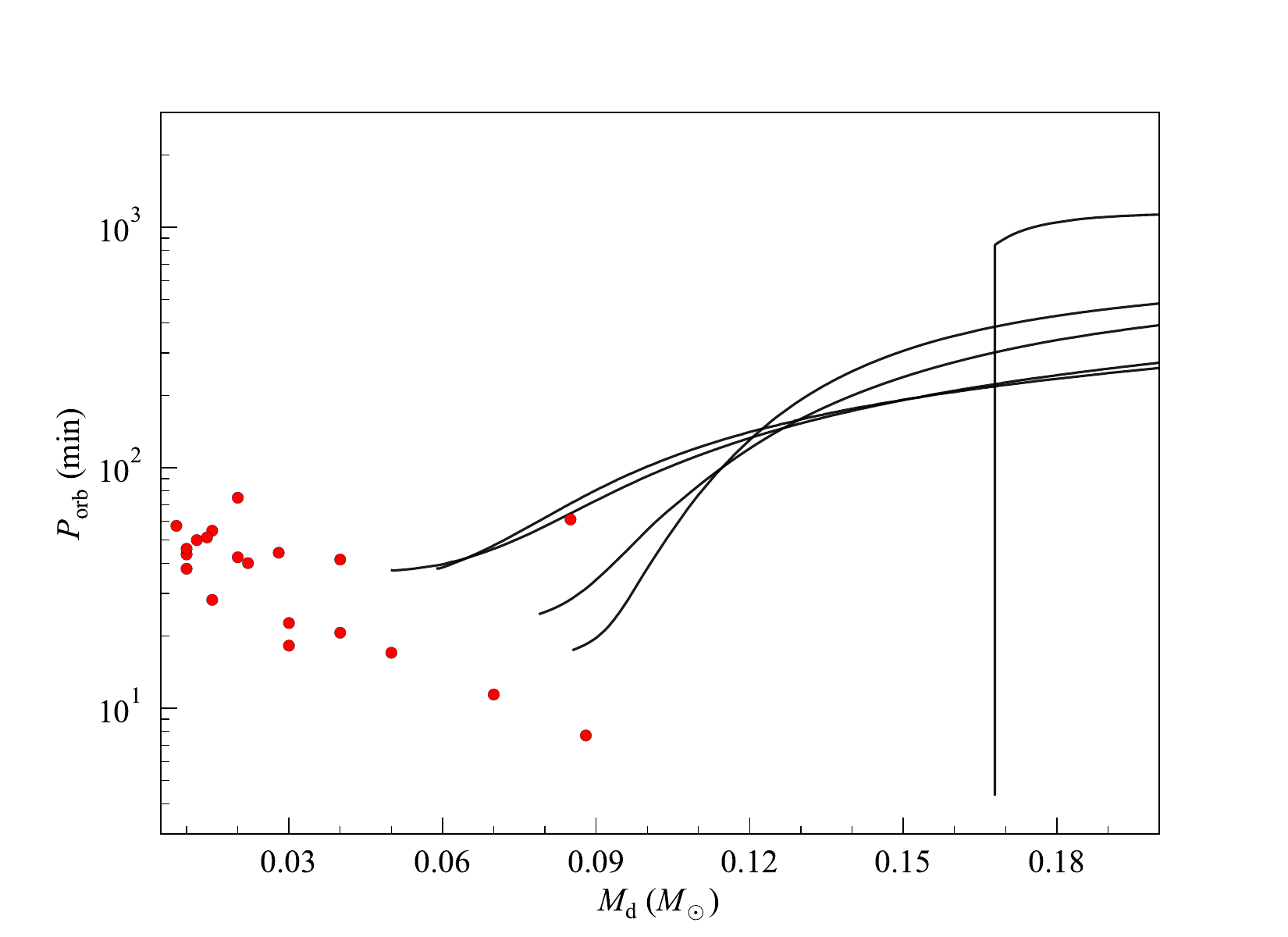}
        \label{f9b}
    }

\caption{Same as Figure \ref{f8}, but for $\beta=1.0$}
\label{f9}
\end{figure*}

\subsection{Evolution into Detached Binaries}

Binary systems hosting massive initial donors or wide primordial orbits develop stable helium cores immediately after the onset of RLOF. The consequent rapid mass transfer drives prominent orbital expansion, which gradually decouples the donor star from the NS accretor and terminates ongoing mass transfer. This evolutionary pathway produces detached binary pulsars with final orbital periods exceeding 9 hours, in which the stripped donor remnants settle into either helium (He) or carbon–oxygen (CO) WDs, dominating the observed population of wide-orbit binary pulsars in the Galaxy.

\begin{table}[htbp]
\centering
\caption{Observed parameters of four PSR-WD binaries.
\label{t1}}
\begin{tabular}{@{}ccccccccccccc@{}}
\hline\hline\noalign{\smallskip}
${\rm Sources}$ & $P_{\rm orb} $ &  $M_{\rm d}$  & $\rm Companion$ &  $\rm Ref. $ \\
			
 & (days) &  ($M_{\odot}$) & type &  \\ 
\hline\noalign{\smallskip}

J1125$-$6014 & 8.75 & $0.30^{+0.03}_{-0.02}$ &  He &1,2  \\

J1811$-$2405 & 6.27 & $0.31^{+0.08}_{-0.06}$ &  He &3,4  \\

J1603$-$7202 & 6.31 & $0.31^{+0.02}_{-0.03}$ &  CO & 5,6 \\

J1946+0904\_P & 6.04 & $0.33^{+0.03}_{-0.02}$ &  CO & 7,8 \\

\hline\noalign{\smallskip}
\end{tabular}
\par
\raggedright
\tablenotetext{}\\{References. (1) \cite{Faul04}, (2) \cite{Lori06}, (3) \cite{Keit10}, (4)\cite{Ng20}, (5) \cite{Lori96}, (6)\cite{Walk22}, (7) \cite{Han25}, (8) \cite{Wang25}}
\end{table}

Figures \ref{f6} and \ref{f7} display the final orbital period–remnant donor mass distributions of detached binaries for $\beta=0.5$ and $\beta=1.0$, respectively. Both the disk-wind and standard isotropic AML models produce a distinct bimodal mass distribution for WD remnants, with He WDs systematically less massive than their CO WD counterparts. Nevertheless, the critical mass threshold separating these two WD populations shows significant model dependence. The disk-wind model features a lower transition mass of $\approx 0.32\,M_\odot$, while the standard model requires a substantially higher critical mass of $\approx 0.43\,M_\odot$ at $\beta=1.0$. This systematic offset is directly attributed to the high AML efficiency of disk winds: accelerated mass transfer efficiently strips the donor stellar envelope at early evolutionary stages, enabling the formation of low-mass CO WDs that are inaccessible within conventional isotropic ejection frameworks. 

The observed pulsar binaries listed in Table \ref{t1} occupy a parameter regime naturally reproduced by disk-wind evolution but inaccessible to standard models. PSR J1125$-$6014 hosts a He WD companion with an orbital period of $P_{\rm orb}=8.75\ \rm days$ \citep{Faul04}. Standard-model reproduction of such an orbital period would require a He WD mass of $M_{\rm d}\simeq 0.23\ M_{\odot}$, which lies below the minimum WD mass $M_{\rm d,min}=0.28\ M_{\odot}$ \citep{Lori06}. PSR J1811$-$2405 has a He WD companion with $M_{\rm d}=0.31^{+0.08}_{-0.06}~M_{\odot}$ and $P_{\rm orb}=6.27~\rm days$ \citep{Ng20}. These observed parameters lie beyond the reach of standard model.

Similarly, PSRs J1603$-$7202 and J1946$+$0904\_P are two NS–WD binaries with CO WD companions and relatively short orbital periods of 6.31 and 6.04 days, respectively \citep{Lori96,Han25}. The standard isotropic re-emission prescription fails to populate this parameter space, as its evolutionary tracks only produce systems with substantially longer periods and higher remnant masses. In contrast, the disk-wind framework naturally reproduces these short-period configurations, providing a physically viable formation channel for the observed population of compact low-mass NS–WD binaries.


Beyond remnant mass properties, the two models also yield distinctly different final orbital configurations. Disk-wind-modulated binaries terminate evolution with maximum orbital periods of tens of days, while standard-model systems expand to periods of hundreds of days. This pronounced difference arises from enhanced disk-wind AML, which continuously counteracts orbital expansion during mass transfer and effectively restricts the final orbital separation of detached systems.



A unique and observationally discriminative prediction of the disk-wind model is the characteristic turnover in the $P_{\rm orb}$–$M_{\rm d}$ relation for He WD binaries (left panels of Figures \ref{f6} and \ref{f7}). In standard isotropic models, this relation follows a strictly monotonic positive trend, whereas disk-wind simulations produce a distinct branch with negative correlation. Parameter tracing demonstrates that this turnover branch originates from binaries with massive initial donors and wide primordial orbits. Such systems sustain vigorous mass transfer, driving powerful disk-wind ejection and strongly amplified AML. The resulting rapid orbital decay overwhelms the intrinsic expansion driven by core structural growth, yielding relatively massive He WD remnants hosted in unexpectedly compact orbits. This non-monotonic feature serves as a robust, observationally testable signature that distinguishes disk-wind-regulated evolution from conventional isotropic AML scenarios.

\subsection{Evolution into Ultrashort-compact Binaries}

Figures \ref{f4} and \ref{f5} quantify the UCXB formation efficiency across model configurations. For disk-wind prescriptions, 21 systems achieve ultra-short orbits ($P_{\rm f} < 1$ hr) at $\beta=0.5$, and 25 systems reach the same ultra-compact regime at $\beta=1.0$. In contrast, the standard isotropic model produces only five ultra-compact systems for both $\beta$ values, demonstrating a substantially suppressed UCXB formation rate under conventional AML assumptions.

Figures \ref{f8} and \ref{f9} compare the $P_{\rm orb}$–$M_{\rm d}$ evolutionary tracks of ultra-compact systems between disk-wind and standard models. Simulated tracks (black curves) are overlaid with observational data compiled by \citet{Wang26} (solid red points). Our simulated final donor masses are systematically higher than observed values due to our simulation termination criteria: calculations cease once a degenerate core forms while a thin non-degenerate envelope remains intact. Continued residual envelope stripping in late evolutionary stages would further reduce the donor mass. Full late-phase evolution would ultimately produce bona fide UCXBs, which subsequently evolve into isolated millisecond pulsars or pulsar–planet systems in advanced stages \citep{Wang26}.

\subsection{Parameter Sensitivity}

Disk-wind-enhanced AML introduces two fundamental revisions to the established evolutionary paradigm of NS LMXBs. First, disk-wind mechanisms naturally produce low-mass CO WD companions, a population underpredicted by standard models. Second, disk-wind feedback boosts UCXB formation efficiency by a factor of approximately five at $\beta=1.0$, indicating that disk winds represent an important, previously underappreciated channel for Galactic UCXB formation.
These results carry broader astrophysical implications for compact binary coalescence rates, isolated MSP production, and gravitational-wave detection prospects for NS–WD and double NS merger events.

We further verify the robustness of our qualitative conclusions against uncertainties in the disk-wind radial profile parameter $\xi$. Our fiducial choice $\xi=0.5$ lies within the observationally and numerically constrained range of $0.3-0.6$. Although this range was primarily derived from observations of black hole XRBs, we consider it applicable to NS XRBs given the similar properties of their disk winds \citep{Pont16}. We acknowledge, however, that our assumption of wind launching primarily from the outer disk radii tends to maximize the specific angular momentum removed, thereby representing a conservative upper limit on the efficiency of wind-driven angular momentum loss.

A larger $\xi$ implies that more mass is ejected from the outer regions of the accretion disk, thereby carrying away more specific angular momentum and driving more compact orbits and longer bifurcation periods. 
Figure \ref{f3} compares the disk wind model for $\xi$=0.5 with the standard model ($\xi$=0). For $\beta=$ 1.0 and $M_{\rm d,i}=1.4\ M_\odot$, the bifurcation periods are 0.57 and 0.93 day for $\xi=0$ and 0.5, respectively.
Notably, varying $\xi$ across this interval has a clear impact on the exact location of the He WD turnover feature. Our calculations show that, when $\xi$ increases from 0.3 to 0.6, the turnover point in the $M_{\rm d}-P_{\rm orb}$ plane shifts from $(0.27\ M_\odot,30.6\ \rm day)$ to $(0.26\ M_\odot,16.3\ \rm day)$.
Nevertheless, all key qualitative predictions—enhanced UCXB formation efficiency and the existence of the diagnostic turnover in the $P_{\rm orb}$–$M_{\rm WD}$ plane—remain qualitatively robust.
Therefore, while detailed quantitative outcomes depend on the specific wind radial structure, our core physical conclusions are universally valid across realistic disk-wind configurations.

Furthermore, we assess the sensitivity of our results to the geometric boundaries of the wind-launching region and the Eddington accretion limit $\dot{M}_{\rm Edd}$. 
In our prescription, $r_{\rm in}$ is not an independent free parameter but is jointly determined by $\beta$, $\xi$, and $r_{\rm out}$, as given by Equation~(\ref{eq:rin}). It denotes the innermost radius from which the disk wind is launched, rather than the physical inner edge of the accretion disk. The values obtained in our models lie in the range $\sim 0.01-0.1\,R_\odot$, which lies outside the true inner boundary of the thin disk. This is physically expected, since disk winds in our model are predominantly driven from the outer, flared regions of the disk, whereas the inner disk remains largely wind-free.
We also test $r_{\rm out}$ over the range 0.5 and 1.0 $r_{\rm RL}$, around our fiducial value of $0.75\,r_{\rm RL}$, and find that the resulting binary evolutionary tracks remain nearly identical, demonstrating the robustness of our conclusions against variations in the assumed outer wind-launching radius. 

Finally, we discuss the implications of relaxing the Eddington-limited accretion assumption. As noted earlier, super-Eddington accretion onto both black holes and NSs powers a variety of luminous accreting systems. Such regimes can be investigated via GRMHD simulations \citep[e.g.,][]{Kwan2026} and have been incorporated into binary evolution calculations \citep[e.g.,][]{Xing2025}. We therefore carried out additional binary evolution simulations without enforcing the Eddington accretion limit. While the net orbital angular momentum loss is reduced in this scenario, the resulting final orbital periods remain substantially shorter than those obtained from the isotropic re-emission model. Collectively, these tests confirm that angular momentum loss driven by disk winds constitutes the dominant physical mechanism behind our main results.

\section{Summary}
\label{sec:Summary}
In this work, we systematically investigate the evolutionary impacts of accretion disk winds in NS LMXBs by implementing a physically motivated disk-wind AML prescription within the MESA stellar evolution code. Through direct comparisons between the disk-wind framework and the conventional isotropic re-emission scheme, we summarize our key findings as follows:

\begin{enumerate}[itemsep=2pt, parsep=0pt]
    \item Orbital evolutionary divergence.  Compared with standard isotropic models, disk-wind-driven AML induces prominent orbital shrinkage and sustains elevated mass-transfer rates. This efficient wind-mediated angular momentum extraction systematically extends the bifurcation period and considerably broadens the initial parameter space favorable for UCXB formation. Furthermore, the mass-dependent and $\beta$-dependent evolutionary behaviors predicted by the disk-wind model deviate substantially from the trends established by standard evolutionary theory.
    
    \item Modified properties of detached binary remnants. Owing to accelerated envelope stripping driven by enhanced disk-wind AML, disk-wind simulations produce detached binaries with systematically shorter final orbital periods and lower-mass CO WD companions relative to standard model predictions. In addition, the disk-wind model yields a characteristic turnover in the $P_{\rm orb}$–$M_{\rm WD}$ relation for He WD binaries, breaking the strict monotonic correlation predicted in standard models and offering a unique, observationally testable diagnostic signature of disk-wind activity.
    
    \item Enhanced UCXB formation efficiency. The disk-wind framework generates far more ultra-compact systems with $P_{\rm f} < 0.042$ day than the standard model, demonstrating a pronounced improvement in UCXB formation efficiency. The systematically higher final donor masses obtained in our simulations arise from our numerical termination criterion, which halts evolution once a degenerate core forms while a residual non-degenerate envelope persists. Continued envelope stripping in late evolutionary stages would further reduce the donor mass, enabling these systems to fully evolve into bona fide UCXBs and eventually produce isolated MSPs or pulsar–planet systems.
\end{enumerate}

We acknowledge a numerical limitation in the high-mass progenitor regime: standard-model simulations with $M_{\rm d,i} > 1.4$–$1.6\,M_\odot$ terminate immediately due to initial Roche-lobe overflow, leaving the bifurcation period unconstrained for these massive systems. Regardless of this limitation, our results strongly suggest that disk-wind-enhanced AML is an essential physical ingredient for reconciling theoretical LMXB evolution with the observed demographics of UCXBs and low-mass WD binary pulsars.

\begin{acknowledgments} We are grateful to an anonymous referee for helpful comments. This work was supported by the Natural Science Foundation of China under grant numbers 12121003 and 12633010.
\end{acknowledgments}

\bibliography{ref}
\bibliographystyle{aasjournal}
\end{document}